\pdfoutput=1

\documentclass[11pt,letterpaper]{article}
\usepackage[T1]{fontenc}
\usepackage{lmodern}

\usepackage[margin=1.03in,includefoot,footskip=20pt]{geometry}
\usepackage{amsmath,booktabs,microtype,graphicx,caption}
\usepackage[hyphens]{url}
\usepackage[numbers,sort&compress]{natbib}
\usepackage[hidelinks]{hyperref}
\DeclareMathSizes{10.95}{10.95}{10}{10}

\newcommand{\heading}{\fontsize{14}{16.5}\selectfont\bfseries}
\makeatletter
\renewcommand\section{\@startsection{section}{1}{0pt}{-2.5ex plus -.5ex minus -.2ex}{1ex}{\heading}}
\renewcommand\subsection{\@startsection{subsection}{2}{0pt}{-2ex plus -.4ex}{.75ex}{\large\bfseries}}
\makeatother
\newcommand{\paperTitle}{AI Agents for Chemical Process Safety: Incident and Enforcement Analysis}
\newcommand{\paperAuthor}{Yichen Wang}
\title{\paperTitle}
\author{\paperAuthor}
\date{}
\hypersetup{pdftitle={\paperTitle},pdfauthor={\paperAuthor}}
\providecommand{\doi}[1]{doi: \href{https://doi.org/#1}{\nolinkurl{#1}}}
\begin{document}
\begin{center}
{\fontsize{17}{20}\selectfont\bfseries AI Agents for Chemical Process Safety:\\Incident and Enforcement Analysis\par}
\vspace{7pt}
{\large Yichen Wang\par}
\vspace{4pt}
{\small Independent Researcher\quad
\href{https://orcid.org/0000-0001-8272-6363}{ORCID 0000-0001-8272-6363}\par}
\end{center}
\begingroup\small
\noindent{\bfseries Abstract}\par
\smallskip\noindent
Analyzing incidents and enforcement actions in chemical manufacturing requires engineers to extract evidence from investigation reports, recommendations, regulations and inspection records. Manual review is laborious, and differences in terminology and filing practices can obscure relevant evidence. We developed a multi-agent system to search documents and query structured data. A supervisor combines the agents' findings into a response with citations. We evaluated the system using a benchmark of 214 standard and 24 adversarial questions and revisited an earlier analysis of 79 US chemical plant incidents. For 193 eligible questions, the system placed a target source among the first five results in 70.6\% of cases across three runs. Conventional retrieval-augmented generation achieved 31.1\% and a single agent achieved 29.0\% in one run each. Interleaving conventional search results by source raised the rate from 31.1\% to 63.2\%. For a piping inspection question, the agents retrieved a citation missed by both comparators. Checking its identifiers showed that the source label named the wrong provision. A separate analysis using fixed queries showed that five process safety management provisions retained their relative ranking when deleted records were excluded. Mechanical integrity accounted for about one fifth of violations of the standard under both counting rules. Tracing an agent's analysis to our derived file revealed 43 constructed cases, precluding independent verification of the original ranking of incident factors. The system could help engineers locate and verify evidence for hazard analyses and mechanical integrity reviews. Its effects on review time and safety outcomes remain unmeasured.

\par
\endgroup
\section{Introduction}
To reconstruct a chemical plant incident, engineers may need to consult several reports for the sequence of events, contributing factors and corrective actions. Comparing incidents across plants also requires extracting consistent information from records that differ in terminology, scope and level of detail. A reviewer investigating corrosion in process piping, for example, may find the damage described in an investigation report yet overlook an inspection recommendation filed under the recipient's name.

The U.S. Chemical Safety and Hazard Investigation Board (CSB) investigates incidents and issues recommendations \cite{csb}. The Occupational Safety and Health Administration (OSHA) specifies process safety management (PSM) requirements in 29 CFR 1910.119 and maintains enforcement records \cite{psm,osdata}. Relating a reported failure to an enforcement pattern requires checking which provision inspectors cited, what deficiency they documented and which facilities and dates the comparison covers.

Wang et al.\ \cite{wang} examined contributing factors in 79 US chemical plant incidents and compared them with enforcement patterns in chemical manufacturing. Design, preventive maintenance and protective measures were the leading contributors. Extending that analysis requires locating the passages that support each classification and checking how the selection of enforcement records affects the resulting counts. Both tasks can be laborious when evidence is distributed across collections.

We developed a multi-agent system to assist with these tasks. Retrieval-augmented generation (RAG) supplies retrieved text to a language model \cite{lewis}. Our system assigns searches to agents specializing in different collections and can query structured records before drafting an answer. We assess how early relevant sources appear in the results and whether the underlying records support an independent check of the earlier findings.

\subsection{Questions and contributions}
We ask six questions. \textbf{RQ1} asks how often a routed system retrieves a designated source and how early it appears. \textbf{RQ2} compares these results with conventional RAG, single-agent retrieval and generation alone. \textbf{RQ3} examines how collection order, routing, reranking, rewriting, premise checks and critique relate to recorded performance and cost. \textbf{RQ4} examines sensitivity to eligibility, target repetition, search depth, reference quality and automated judges. \textbf{RQ5} asks which enforcement patterns reported by Wang et al.\ \cite{wang} persist under alternative counting rules and how reviewers assessed the generated analyses. \textbf{RQ6} asks how the origin and construction of records constrain engineering interpretation.

To answer these questions, we
\begin{enumerate}
\setlength{\itemsep}{2pt}\setlength{\parskip}{0pt}
\item describe a supervisor that allocates document search, contributing-factor reasoning and structured queries across complementary sources,
\item compare ten recorded executions using separate populations for retrieval, answer grading, routing and database tasks,
\item distinguish early ranking from target availability by changing the order of fixed candidate lists and examining component configurations and costs,
\item quantify sensitivity to repaired references, repeated targets and the choice of grading framework, and
\item trace generated claims to source records, test the sensitivity of enforcement patterns to record selection and examine whether the incident data support an independent comparison.
\end{enumerate}
Sections~\ref{sec:data}--\ref{sec:method} describe the evidence and design. Sections~\ref{sec:results}--\ref{sec:human} connect the benchmark results to engineering examples and human assessments. The outcomes concern evidence discovery and analysis. Assessing changes in plant operation would require a separate study.

\section{Background and related work}
\subsection{From equipment failure to contributing factors}
The Center for Chemical Process Safety treats asset integrity and learning from incidents as distinct elements of risk-based process safety \cite{ccps}. The distinction matters when coding a release. A corroded line describes physical damage. Whether inspection planning, training or a change in service contributed to that damage is a separate question. Equipment failure studies classify the initiating events and equipment involved \cite{kid}. Systems approaches extend the inquiry to organizational controls and feedback \cite{lev}. The second type of claim generally requires evidence beyond a sentence naming the failed component.

Analyses of CSB investigations extract scenarios, causes and consequences from the same narrative \cite{park}. Wang et al.\ \cite{wang} classified contributing factors in 18 categories. Their three leading categories were design, preventive maintenance, and safeguards, controls and layers of protection. A missed inspection might concern both preventive maintenance in an incident investigation and mechanical integrity in an enforcement record. The categories overlap in engineering scope, but the records need not concern the same facility or event. Such analyses require decisions about which cases qualify and whether a case receives several factor codes. Retrieving a report is a prerequisite for checking a coding decision. It leaves the decision itself unresolved.

\subsection{Process safety management and enforcement}
The PSM standard distinguishes process safety information, process hazard analysis (PHA), operating procedures, mechanical integrity and management of change \cite{psm}. A passage about piping may be pertinent to several paragraphs. For example, the technical basis of a change in service and the inspection history of the line answer different questions. Section and paragraph identifiers help locate the text, while scope and applicability require facts about the process.

An enforcement record adds the inspection, cited standard and case history. OSHA describes how information can change as cases proceed \cite{osdata}. A count of cited inspections collapses several violations under one inspection identifier. A count of violation rows preserves them. Neither supplies exposure time or a denominator of all facilities at risk. The quantitative analysis below keeps the two units separate.

\subsection{Ranking evidence across collections}
A lexical ranker such as BM25 scores the occurrence of query terms using collection statistics \cite{bm}. Dense passage retrieval compares learned representations of questions and passages \cite{dpr}. Exact codes favor lexical specificity, whereas a question about a thinned pipe may share little wording with a finding about loss of wall thickness. Rank fusion can combine lists whose scores are difficult to compare directly \cite{rrf}. A cross-encoder can then score query and candidate together, at a cost that grows with the number of pairs \cite{cross}.

These operations have distinct effects on retrieval-augmented answers. Rewriting can change which records enter the candidate set \cite{rewrite}. Reranking a fixed set changes the order in which records compete for limited context. Even a well-ranked list from each source can perform poorly at a small cutoff if whole collections are appended sequentially. We therefore examine ordering both within and across collections.

\subsection{Tool use, coordination and revision}
ReAct interleaves reasoning with actions and observations \cite{yao}. AutoGen coordinates agents through conversation \cite{autogen}. In a process safety inquiry, the supervisor can instead dispatch a defined set of searches in parallel and assemble the results in a shared state. This design makes it possible to examine which sources were requested separately from how the answer was written.

Feedback also enters at different stages. Reflexion retains verbal feedback across trials \cite{reflex}, while Self-RAG learns when to retrieve and critique using reflection tokens \cite{selfrag}. The critic studied here evaluates a draft after retrieval. Revision may qualify an assertion without moving a single record in the list. This is why a retrieval measure alone has limited value for judging that component.

\subsection{Language models in chemical engineering and safety}
Chemistry agents have used specialized tools to obtain information and perform calculations \cite{bran}. In hazard and operability (HAZOP) studies, researchers have examined whether generated scenarios are technically sound and how retrieved knowledge can complement descriptions of process diagrams \cite{lee,elhosary}. A plausible deviation or consequence still needs a basis in the equipment and service under review. We examine which records an engineer can inspect to check an answer about a past incident.

Extraction from OSHA lockout/tagout narratives \cite{sabetta} and analysis of causal chains in chemical accident investigations \cite{li} impose structure on individual accounts. Graph-based safety question answering uses relationships between entities to retrieve related evidence \cite{zhang}. Here the link between a narrative and a count often runs through a regulatory paragraph or an industry code. Maintaining those identifiers and the query definition allows a reviewer to inspect the connection even when the underlying sources have different units.

\subsection{Evaluating records and answers}
Discounted gain rewards relevant results near the head of a list \cite{ndcg}. Heterogeneous benchmarks such as BEIR test transfer across collections \cite{beir}. In a domain benchmark, repeated questions about the same document can make the result especially sensitive to a few sources. Overlap between question sets or training and evaluation material can further favor familiar examples \cite{overlap}. A test of record lookup with a supplied identifier and a test of discovery from a symptom should be interpreted separately.

RAGAs and DeepEval assess aspects of support relative to retrieved context \cite{ragas,deep}. G-Eval provides criteria for grading generated text, while ARES incorporates human judgments into evaluation \cite{geval,ares}. Model judges can exhibit preferences related to presentation or model identity \cite{judge,bias}. Comparing two implementations on identical answers helps expose sensitivity to the grading procedure. It does not provide an independent truth label. Citation evaluation also distinguishes whether claims have citations from whether the cited material supports them \cite{cite}.

\subsection{Position of this study}
We trace each result from the selection of a source through the position of its records in the returned list to the conclusion those records support. We combine a fixed-candidate ordering analysis with individual source checks and a structured count comparison so that success at one step can be distinguished from success at the next.

\section{Data sources and benchmark construction}\label{sec:data}
\subsection{Document collections and analytical views}
Table~\ref{tab:corpus} describes the files available for inspection on December 22, 2026. The CSB extraction summaries, dated November 19, 2025, identify separate report and recommendation files. The 607 recommendation paths carry 80 incident labels. A file can discuss several actions or updates to an earlier recommendation. In the report worksheet, 42 of 126 entries are flagged as chemical manufacturing under the North American Industry Classification System (NAICS 325). This project classification does not define the population of questions.

\begin{table}[htbp]
\centering
\caption{Local inventory. Counts at left refer to extraction summaries or processed data rows. Staged passages are rows of search input files. Asterisks indicate sampled inputs and dashes indicate units without a corresponding count here. The combined total includes the enforcement rows above.}%
\label{tab:corpus}%
\small\setlength{\tabcolsep}{3pt}
\begin{tabular*}{\linewidth}{@{\extracolsep{\fill}}lrrr@{}}
\toprule
Source and role & Unit & Count & Staged passages\\
\midrule
CSB investigations & Report paths & 126 & 37,241\\
CSB recommendations & PDF paths & 607 & 1,156\\
OSHA regulations & Text & --- & 16,336\\
OSHA accident narratives & Rows & 165,350 & 165,350\\
General duty collection & Rows & 970,434 & 138,393*\\
Violation records & Rows & 13,153,867 & 362,198*\\
Inspections & Rows & 5,140,702 & ---\\
Eight enforcement views combined & Rows & 37,873,661 & ---\\
\bottomrule
\end{tabular*}
\end{table}

The document preparation workflow converts PDFs to text, including optical character recognition for CSB material, and segments text with source identifiers and metadata. The retrieval configuration specifies an 800-token target with 100-token overlap and 1,024-dimensional embeddings from \texttt{text-embedding-3-large}. Source-specific processing and structured narratives can produce different lengths. The available files establish the scale of preparation. The exact contents of the ChromaDB index at each historical execution remain uncertain.

For structured query language (SQL) analysis, DuckDB exposes local tables. The eight-view total combines accidents, inspections, optional information, related activities, strategic codes, violation events, general duty text and violations. It counts each view once, excluding alternate structured copies. A single inspection can contribute rows to several views. Even within one source, the October 25, 2025 raw violation file has 13,154,203 records compared with 13,153,867 processed rows. We use the processed version for the count replay in Section~\ref{sec:applications}.

\subsection{Questions and target evidence}
Each benchmark item specifies a question and reference material, with fields for expected workers, evidence identifiers or analytical results where applicable. The standard set contains 214 distinct questions. We keep 24 adversarial items separate from the main comparisons. Of the 193 retrieval-eligible items, source labels identify 166 automatically generated, 12 synthetic and 15 external questions. Templates can supply a report number, date or standard code drawn from the same material used to define the target. This favors lookup and creates dependence between question construction and evaluation.

Domain labels place 104 eligible questions in process safety, 56 in an undetermined group, 20 in general industry, ten in construction and three in general duty. The task categories are distinct from domain labels. Twelve database questions lack a document retrieval objective. Six cross-collection items and three regulatory items also fall outside the retrieval analysis after review identified problems including section headings without operative text and misattributed passages. Each remaining item has at least one target. We retain other tasks on their own eligibility rules (Table~\ref{tab:scope}).

\begin{table}[htbp]
\centering
\caption{Populations for each analysis. The benchmark review examines test materials. The response review examines generated analyses. Neither adds a benchmark run.}%
\label{tab:scope}%
\small\setlength{\tabcolsep}{3pt}
\begin{tabular*}{\linewidth}{@{\extracolsep{\fill}}lrrr@{}}
\toprule
Analysis & Unit per run or study & Eligible & Coverage\\
\midrule
Rank and availability & Standard queries & 193 & Ten runs\\
Worker selection & Standard queries & 214 & Routed system\\
Answer correctness & Standard queries & 210 & Ten runs\\
Faithfulness & Scored answers & 213--214 & Ten runs\\
Citation matching & Scored answers & 151--153 & Full runs\\
SQL execution / result & Analyst tasks & 13 / 9 & Full runs\\
Framework agreement & Paired answers & 237--238 & Separate run\\
Benchmark review & Items & 40 & 15 revisited\\
Response review & Cards & 15 & Two raters\\
\bottomrule
\end{tabular*}
\end{table}

\subsection{Independent and derived inputs}
The comparison with published work uses a separate enforcement ledger and a derived contributing-factor file. The latter contains 237 rows under 79 names, including 43 constructed incident names with factor assignments influenced by the reference study. This makes it suitable for tracing how an analytical input reaches an answer, but precludes independent confirmation of factor rankings. A search for the generated name pattern found no occurrences in the standard questions or the ten primary generation files. This check cannot rule out unmarked derivatives, pretraining exposure or familiarity with public reports.

\section{How the agents assemble evidence}\label{sec:architecture}
\subsection{Supervisor and shared state}
\begin{figure}[htbp]
\centering
\includegraphics[width=\linewidth]{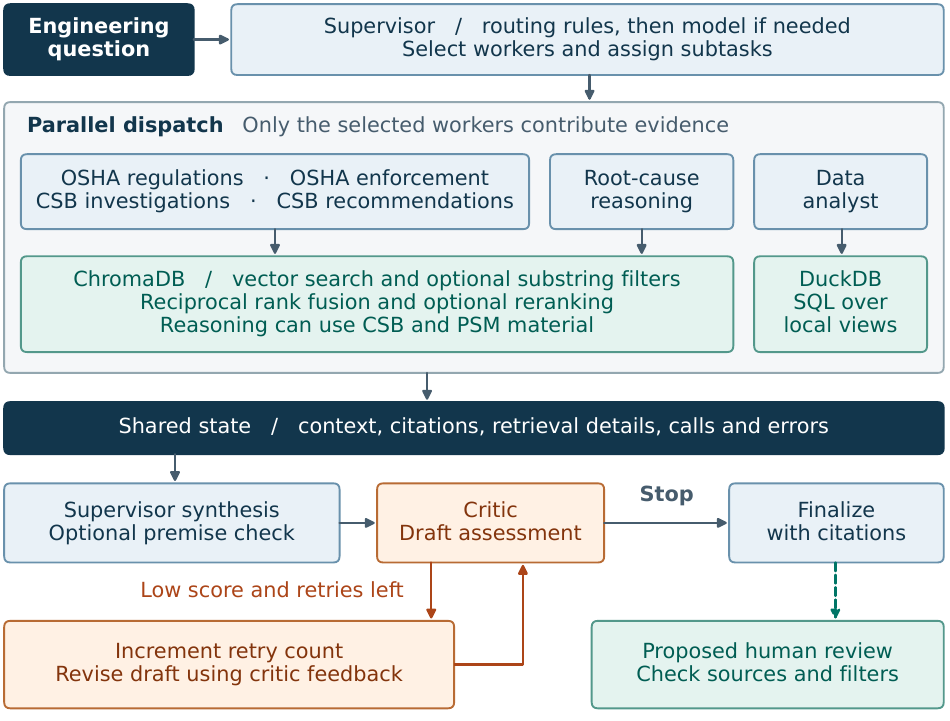}%
\caption{Evidence flow for a routed question. The supervisor can dispatch several workers. A low critic score returns the draft for revision if retries remain. A passing score or an exhausted retry allowance ends the loop. The dashed path identifies a proposed engineering check outside the system.}%
\label{fig:architecture}%
\end{figure}

A question about a piping failure may require an investigation finding, an inspection citation and the text of a standard. The supervisor assigns each part to a specialized agent, or worker, and combines the evidence before drafting an answer (Figure~\ref{fig:architecture}). Workers can share a large language model (LLM) while using different tools and instructions. A LangGraph workflow passes a shared state between planning, execution, synthesis and assessment.

The state carries the original question, selected tasks, retrieved context, citations, analytical details, tool calls and errors. Later stages add the proposed answer, assessment and retry count. Preserving the original question matters for a query about a named facility. A concise search string may omit the location even though the worker still needs it to restrict the search. On return, a source identifier connects the passage to its collection. The evaluator aligns passages with citations in traversal order and appends reasoning or analytical blocks. This assembled context determines the order evaluated below.

\subsection{Selecting and decomposing tasks}
The supervisor first applies regular expressions for recognizable tasks. A reference to a regulatory section, an enforcement record identifier and the name of an incident can indicate different sources in one question. The fast route combines compatible matches and suppresses competing assignments in specified cases. If the rules do not settle the plan, a model receives the question and worker descriptions and returns a structured plan identifying workers and subtasks. The supervisor dispatches the selected tasks in parallel and collects their results before synthesis.

The choice of rule has consequences for both accuracy and cost. Sending a question about an OSHA citation directly to enforcement limits the number of irrelevant regulations that can precede it. The same choice could omit a useful explanation of the event from a CSB report. We evaluate whether the selected set matches the benchmark's expected set and separately whether the assembled evidence includes a target. These tests can disagree even for a single-source question.

\subsection{Document workers and contributing-factor reasoning}
The regulations worker searches the wording of standards and can retain a paragraph identifier. The enforcement worker searches accident and violation narratives and can use case or facility information. The incident worker searches CSB investigation text for the sequence of events, equipment and findings. The recommendations worker searches a separate collection for actions, addressees and follow-up. This separation allows a question about notification of a fire department to reach a recommendation even if the incident report contains many other references to emergency response.

The root-cause reasoning worker can search OSHA definitions using a fixed PSM query and separately search CSB investigations and recommendations. Only the investigation citations pass through this worker's citation field. The scored list thus omits some evidence the worker may have seen. It can relate an initiating event to contributing conditions described in the retrieved text. Such a synthesis remains an interpretation. A failure mode in an inspection report, an investigator's conclusion and a proposed mechanism should be distinguished when an engineer checks the cited material. In particular, a recommendation to improve a safeguard cannot by itself establish that the safeguard failed in the incident.

\subsection{Structured analysis}
The data analyst receives database schema information and generates SQL for DuckDB. The implementation checks for prohibited statements, imposes execution limits and supports query correction and result checking. A response can include tabular output, the executed query and an error field. Execution errors must be inspected separately from the presence of a query string.

A request for the number of inspections with a PSM citation illustrates the planning problem. The analyst needs an inspection date field, a sector filter, a definition of the standard code and a key for counting distinct inspections. Counting rows after joining inspections to violations answers a different question if one inspection has several violations. A reviewer needs access to both the filter and the aggregation. Section~\ref{sec:applications} examines defined queries independently of the analyst's ability to generate them.

\subsection{Rewriting, filtering and candidate retrieval}
A document worker can reformulate its assigned question for search. It can derive metadata constraints from the original wording, including a facility, state or identifier where supported. The search can relax filters when the initial result is empty. A fallback broadens coverage at the price of admitting similarly named facilities or records from a different jurisdiction. The configured result requests allow 25 for the enforcement worker and ten for the other document workers. Returned counts depend on matches and on the workers selected.

The search tool obtains vector neighbors from ChromaDB. For up to three extracted terms it can also request five neighbors apiece subject to a document substring constraint. This second path still ranks by vector proximity. A term acts as a filter and receives no BM25 term-frequency weight. An exact standard number can therefore narrow the candidates, while a missing or differently formatted number may prevent a match in that branch.

\subsection{Rank fusion and reranking}
Within a tool, the dense results form one list. The tool appends constrained search results in term order to form a second list, without resetting rank between terms. Let $d_{\ell i}$ denote the identifier at position $i$ in list $\ell$, starting at one. The implementation accumulates a weighted reciprocal rank fusion (RRF) score \cite{rrf},
\[
 S(d)=\sum_{(\ell,i)\,:\,d_{\ell i}=d}\frac{b_{\ell i}}{60+i}.
\]
The multiplier is two for a requested document type that matches the candidate metadata and one otherwise. Each occurrence contributes, including repeated identifiers in the second list. The tool groups by identifier and sorts on decreasing $S$. Thus a passage that survives several constrained searches can move ahead of a high-ranking neighbor seen only once.

The configured cross-encoder, \texttt{BAAI/bge-reranker-v2-m3}, reranks up to 30 fused candidates. A lexical fallback is available. After truncation, the tool removes a candidate if any accepted passage contains at least 85\% of its distinct lowercase four-word sequences. It leaves the vacated positions unfilled. The records do not identify the backend that served every request. Disabling this step preserves both search paths and RRF. This local operation is distinct from globally ranking all material returned by several workers.

\subsection{Synthesis, premise checks and critique}
The supervisor drafts an answer from the worker results. A premise check during synthesis can identify a question that assumes the presence of an entity absent from the evidence and prompt a qualified answer. An unsuccessful search establishes only that the entity was missing from that context. An engineer would need to check spelling, alternative identifiers and corpus coverage before inferring absence from a collection.

A critic assesses the draft using instructions suited to quantitative or qualitative answers. The configured acceptance threshold is 0.8 with at most two retries. A low score with remaining retries increments the counter and directs a revision using the critic's feedback. The revised draft returns to the critic. The loop does not automatically repeat the searches. When retries run out, finalization can return a qualified best effort with citations. With critique disabled, the assessment path assigns a passing score. A passing score is an internal stopping decision.

\subsection{Evaluated implementation}
All five configured model roles specify \texttt{deepseek-v4-flash} at temperature zero. Per-call temperature is zero in the comparators and unrecorded in the routed runs. The code identifies available paths and default parameters. Saved calls and outputs provide the evidence of execution. In particular, a later revision used for component comparisons adds enforcement rules for general duty and recognized hazards and suppresses some reasoning or recommendation assignments when enforcement matches. Appendix~\ref{app:versions} gives the revision identifiers and a remaining import discrepancy. We make no assumption that a current installation exactly reproduces these historical executions.

\section{Evaluation methodology}\label{sec:method}
\subsection{Recorded executions and comparison conditions}
\begin{figure}[htbp]
\centering
\includegraphics[width=\linewidth]{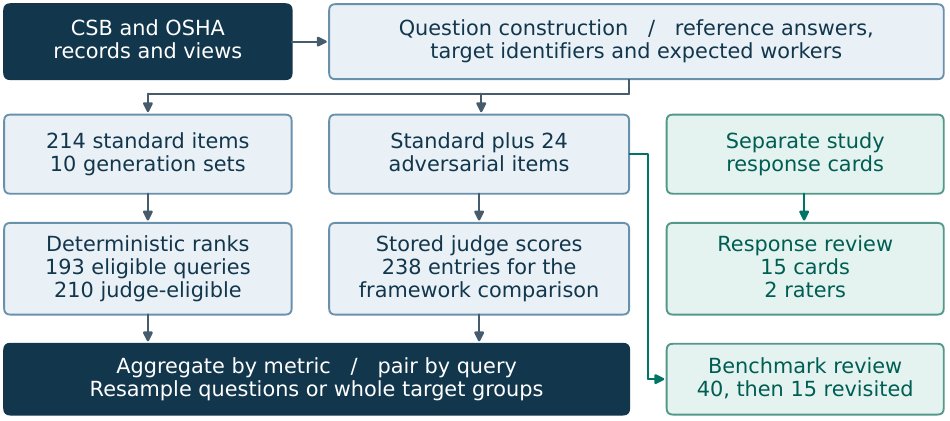}%
\caption{Question construction and evaluation populations. The main comparison uses ten runs of the standard set. The framework comparison uses one separate generation including adversarial items. The benchmark review tests the quality of the questions and reference material. The response review evaluates a separate set of generated answers.}%
\label{fig:design}%
\end{figure}

We matched the text and order of all 214 standard queries in each generation to the scoring dataset and checked the generation digests in the deterministic and model-based scoring files. Figure~\ref{fig:design} separates the main comparison from the study of scoring frameworks and the two human assessments. We reused stored answers and judge outputs throughout.

The full system has three executions, s1--s3, with sample seeds 1, 2 and 3. Each contains the entire standard set. The seeds identify repetitions and do not demonstrate independent sampling of model responses. Each other configuration has one recorded execution and a null sample seed.

Vanilla RAG searches all four document collections with the original query. The single agent rewrites it once and uses one search string across the same tools. Both append the results in tool order, with a recorded request of ten per collection and no pooled reranker. The generation-only control receives no retrieved material. Four further configurations each disable one function of the routed system, namely final reranking, critique, premise checking or worker rewriting. These executions also differ from the full runs in code revision. All contrasts describe observed configurations.

\subsection{Identifier matching and ranking}
For each eligible question $q$, let $T_q$ be the list of target identifiers and $m_{qi}$ indicate a match at position $i$ of the stored context. The scorer uses a chunk identifier or, if the field is absent, a document identifier. It removes a terminal \texttt{\_chunk\_N} with integer $N$ from either side before comparison. A different passage of the same base document can receive credit. We also score literal identifiers. For a list of length $L_q$, define $R_q$ as the first matching rank and set $R_q=\infty$ on a miss. With $n=193$,
\[
 H(k)=\frac{1}{n}\sum_q \mathbf{1}\{R_q\le k\},\qquad
 \mathrm{MRR}=\frac{1}{n}\sum_q\frac{1}{R_q}, \qquad
 A=\frac{1}{n}\sum_q\mathbf{1}\{R_q\le L_q\}.
\]
Hit@5 is $H(5)$, mean reciprocal rank (MRR) gives greater weight to earlier first matches, and availability $A$ uses every saved position. Short or empty lists stay in the denominator. Normalized discounted cumulative gain (NDCG) uses the mean over queries of
\[
 \mathrm{NDCG}_q(5)=
 \frac{\sum_{i=1}^{\min(5,L_q)}m_{qi}/\log_2(i+1)}
 {\sum_{i=1}^{\min(5,|T_q|)}1/\log_2(i+1)}.
\]
The historical scorer credits each matching position without deduplicating the list. Its ideal gain uses the original target count. Repeated matches could therefore exceed the nominal ideal, although none did here. One matching record suffices for a hit even when an answer requires several sources.

\subsection{Routes, generated answers and calculations}
For tool selection we compare the unordered sets of expected and inferred workers after harmonizing names. The evaluator derives worker labels from the assembled context. In all three full runs these sets agree with the supervisor's recorded plan. The comparator sets follow from their fixed designs. For citations, the deterministic check extracts distinct OSHA standards and enforcement identifiers from each answer and measures the fraction found in the context or its metadata, allowing hierarchical standard matches. We average over answers with recognizable identifiers. This measures traceability of codes, leaving the support for specific statements open.

DeepEval scores faithfulness by assessing claims against supplied material. A separate G-Eval criterion compares the response with an expected answer \cite{deep,geval}. We average available scores on their reported zero-to-one scale. The main judge was \texttt{qwen3.7-flash} at temperature zero. For correctness we exclude four entries whose references are unsuitable for grading, keeping the original judgments on the other 210. We also compare two frameworks on identical generations at two judge temperatures. Section~\ref{sec:validity} reports the paired results.

The historical SQL execution indicator checks whether the output contains analytical details and screens the query string for the word \emph{error}. For tasks with result references, correctness weights the row-count match by 0.4 and sample-value agreement by 0.6. We inspected the fields supplied to each test. The enforcement count comparison uses a separate execution of predefined SQL against local files.

\subsection{Uncertainty and cost}
We subtract each query's mean hit indicator over the three full runs from its indicator in a comparison run. We use 10,000 paired bootstrap samples with replacement and report the 2.5th and 97.5th percentiles of mean differences \cite{boot}. A second analysis resamples whole groups of identical sorted target lists. The intervals describe changes in the mix of observed questions conditional on these runs. We report Holm-adjusted tests within two comparison families \cite{holm} and give the procedure in Appendix~\ref{app:statistics}. We reconstructed the estimated model cost of all 5,655 calls at the logged rates of USD 0.14 and 0.28 per million prompt and completion tokens, respectively. Each run total divided by 214 excludes embeddings, ranking hardware, infrastructure, data preparation, subsequent judges and human review. These are estimates of token use valued at configured rates, without invoice verification.

\subsection{Expert review of benchmark materials and generated responses}
The \emph{benchmark review} asked whether each question was clear, its reference answer accurate and the supporting context sufficient to judge an answer. Reviewers first rated a stratified sample, then reassessed selected items to distinguish the effect of repairs from shifts in scoring (Section~\ref{sec:benchmarkreview}). The \emph{response review} asked how closely generated analyses agreed with published findings and whether additional claims had support (Section~\ref{sec:human}). A high score on one review cannot establish the quality measured by the other.

The same two unpaid chemical engineering reviewers completed both reviews. Both were former colleagues or collaborators of Yichen Wang. They scored independently without AI assistance and gave verbal permission for participation and publication of aggregate results. Wang prepared or revised the materials. We excluded his separate benchmark review scores to avoid author bias. Only the two reviewers' scores entered either analysis.

\section{Benchmark results}\label{sec:results}
\subsection{Early retrieval and availability}
\begin{figure}[htbp]
\centering
\includegraphics[width=\linewidth]{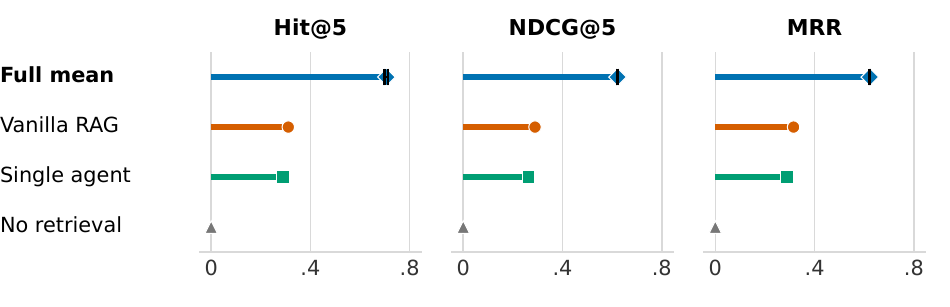}%
\caption{Retrieval scores on 193 questions. Black bars show one sample standard deviation across three full runs and are narrow relative to the markers. The other configurations each have one run. The common horizontal scale starts at zero.}%
\label{fig:systems}%
\end{figure}

Table~\ref{tab:systems} reports every execution. The full runs placed at least one target in the first five positions for 138, 136 and 135 questions. Their mean Hit@5 was 70.6\% with a sample standard deviation of 0.79 percentage points. Mean NDCG@5 was $0.622\pm0.002$ and MRR was $0.622\pm0.001$ (mean $\pm$ sample standard deviation). Vanilla RAG reached 31.1\% and the single agent reached 29.0\%. The empty context of the generation-only control gives zero retrieval scores by construction (Figure~\ref{fig:systems}).

\begin{table}[htbp]
\centering
\caption{Recorded executions. Hits and NDCG use rank five. The Any column counts questions with a match anywhere and depth is mean list length. All retrieval measures use 193 queries. Faith is mean faithfulness over 214 answers (213 for s2 and no retrieval). Correct is mean answer correctness over 210.}%
\label{tab:systems}%
\small\setlength{\tabcolsep}{3pt}
\begin{tabular*}{\linewidth}{@{\extracolsep{\fill}}lrrrrrrrr@{}}
\toprule
System & Hits & Hit (\%) & NDCG & MRR & Any & Depth & Faith & Correct\\
\midrule
Full s1 & 138 & 71.5 & 0.624 & 0.622 & 143 & 12.0 & 0.969 & 0.750\\
Full s2 & 136 & 70.5 & 0.623 & 0.621 & 142 & 11.2 & 0.962 & 0.720\\
Full s3 & 135 & 69.9 & 0.619 & 0.624 & 141 & 11.7 & 0.969 & 0.759\\
\midrule
Vanilla & 60 & 31.1 & 0.289 & 0.315 & 140 & 27.9 & 0.969 & 0.698\\
Single agent & 56 & 29.0 & 0.263 & 0.288 & 136 & 28.3 & 0.956 & 0.701\\
No retrieval & 0 & 0.0 & 0.000 & 0.000 & 0 & 0.0 & 0.999 & 0.415\\
\midrule
Reranking off & 100 & 51.8 & 0.393 & 0.395 & 132 & 11.4 & 0.959 & 0.682\\
Critic off & 136 & 70.5 & 0.622 & 0.627 & 140 & 11.9 & 0.967 & 0.735\\
Premise off & 136 & 70.5 & 0.611 & 0.612 & 139 & 11.5 & 0.963 & 0.735\\
Rewriting off & 144 & 74.6 & 0.662 & 0.677 & 151 & 11.5 & 0.963 & 0.760\\
\bottomrule
\end{tabular*}
\end{table}

The difference narrowed with depth. The full runs found targets anywhere in 143, 142 and 141 lists compared with 140 for vanilla and 136 for the single agent. Both vanilla and the respective full run found a target on 123, 122 and 120 questions. The full runs alone found one on 20, 20 and 21, while vanilla alone did so on 17, 18 and 20. Mean list lengths were 11.6 for the full system, 27.9 for vanilla and 28.3 for the single agent. In the three full runs, 56, 55 and 55 lists had fewer than five entries. Both retrieval comparators filled all five slots. The full lists included 10, nine and 12 entries with empty text, none matching a target. Among lists with a hit anywhere, the median first matching position was one in the full runs and eleven in both comparators.

\subsection{How collection order changes the comparison}
Regulations occupied 961 of 965 top-five slots across 193 vanilla lists and 963 of 965 for the single agent. An engineer examining only the first five results would therefore see almost exclusively regulatory text, even for questions about specific incidents (Table~\ref{tab:categories}). Vanilla retrieved a target in the first five for 49 of 52 regulatory questions, above every full run. It did so for none of the 35 incident questions. On the separately tagged process safety subset the full counts were 83, 84 and 80 out of 104, against 60 for vanilla.

\begin{table}[htbp]
\centering
\caption{Top-five hits by task. Columns s1--s3 denote full runs, V denotes vanilla and S denotes single agent. Asterisks apply round-robin ordering to stored results starting in the original collection order. These columns reuse the same candidates.}%
\label{tab:categories}%
\small\setlength{\tabcolsep}{3pt}
\begin{tabular*}{\linewidth}{@{\extracolsep{\fill}}lrrrrrrrr@{}}
\toprule
Category & Eligible & s1 & s2 & s3 & V & V* & S & S*\\
\midrule
Regulatory fact & 52 & 43 & 45 & 41 & 49 & 45 & 45 & 44\\
Enforcement fact & 18 & 17 & 17 & 16 & 0 & 16 & 0 & 17\\
General duty & 30 & 9 & 8 & 10 & 0 & 9 & 0 & 11\\
Violation & 37 & 33 & 31 & 33 & 0 & 23 & 0 & 22\\
Enforcement analysis & 8 & 0 & 0 & 0 & 0 & 2 & 0 & 2\\
Incident fact & 35 & 25 & 24 & 23 & 0 & 17 & 0 & 15\\
Synthetic reasoning & 12 & 11 & 10 & 11 & 11 & 10 & 11 & 9\\
Cross-collection & 1 & 0 & 1 & 1 & 0 & 0 & 0 & 0\\
\bottomrule
\end{tabular*}
\end{table}

\begin{figure}[htbp]
\centering
\includegraphics[width=\linewidth]{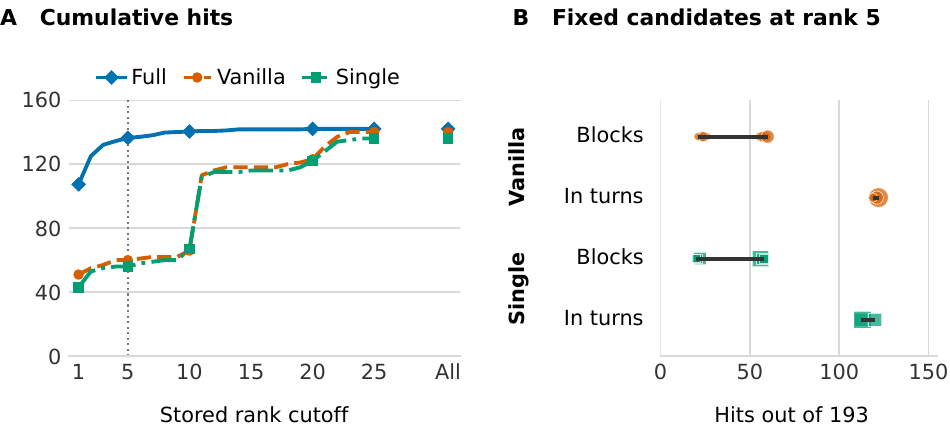}%
\caption{A. Questions with a target through each stored rank on 193 queries. The full curve averages three runs. The All marker uses each complete list, with unequal depths across systems. B. Top-five counts for the 24 orders of each comparator's fixed collections, concatenated as blocks or interleaved in turns. Lines span the range and larger symbols indicate more orders with the same count.}%
\label{fig:ordering}%
\end{figure}

We reconstructed both stored comparator lists by concatenating regulations, enforcement, investigations and recommendations in that order. We then permuted the four blocks in all 24 orders. A second diagnostic took one result from each collection in turn, skipping exhausted lists and preserving order within each collection. We verified that the multiset of identifiers stayed fixed for each query. Figure~\ref{fig:ordering} shows the effect of the two procedures.

Block permutations produced 21--60 hits for vanilla and 20--58 for the single agent. Interleaving gave 119--122 and 112--120. Starting in the original order, vanilla rose to 122/193 (63.2\%) and the single agent to 120/193 (62.2\%). Vanilla gained 67 hits and lost five, a net gain of 32.1 percentage points (paired 95\% interval 24.9 to 39.4). Its difference from the full mean narrowed from $-39.6$ to $-7.4$ points (interval $-13.8$ to $-1.0$). The change required no search or answer generation. It demonstrates how presentation order affects the metric. The search budgets, selected collections and candidate quality still differ.

\subsection{Configurations, routing and costs}
The largest component contrast was $-18.8$ points with final reranking disabled (Table~\ref{tab:effects}). With rewriting disabled the point estimate was higher by 4.0 points, but the interval included zero. Premise checking and critique each showed small retrieval differences with intervals spanning both directions. These results leave open the possibility of important changes in the answers.

\begin{table}[htbp]
\centering
\caption{Hit@5 changes from the full mean in percentage points on 193 questions. The 95\% intervals resample queries or 125 target groups. Adjusted two-sided tests use the query bootstrap. Estimated token cost averages 214 questions per execution.}%
\label{tab:effects}%
\small\setlength{\tabcolsep}{3pt}
\begin{tabular*}{\linewidth}{@{\extracolsep{\fill}}lrrrrr@{}}
\toprule
Configuration & $\Delta$ & Query interval & Group interval & $p_{\rm adj}$ & USD/query\\
\midrule
Vanilla & $-39.6$ & $[-47.2, -32.0]$ & $[-49.6, -29.6]$ & 0.0021 & 0.001505\\
Single agent & $-41.6$ & $[-48.9, -34.4]$ & $[-51.1, -32.0]$ & 0.0021 & 0.001508\\
No retrieval & $-70.6$ & $[-76.5, -64.6]$ & $[-77.5, -63.3]$ & 0.0021 & 0.001089\\
Reranking off & $-18.8$ & $[-24.5, -13.3]$ & $[-25.5, -12.5]$ & 0.0028 & 0.002891\\
Critic off & $-0.2$ & $[-3.8, 3.3]$ & $[-4.2, 3.8]$ & 1.0000 & 0.001640\\
Premise off & $-0.2$ & $[-3.6, 3.1]$ & $[-3.3, 2.9]$ & 1.0000 & 0.002971\\
Rewriting off & $+4.0$ & $[-0.2, 8.1]$ & $[-0.3, 8.4]$ & 1.0000 & 0.002753\\
\bottomrule
\end{tabular*}
\end{table}

\begin{figure}[htbp]
\centering
\includegraphics[width=\linewidth]{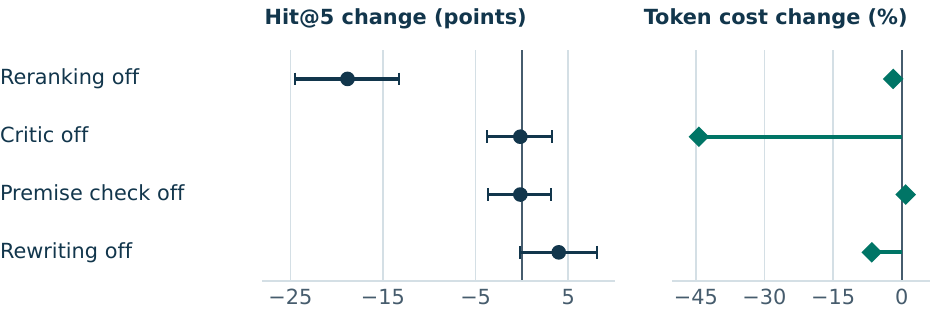}%
\caption{Four single-run variants relative to the full mean. Left, percentage-point changes in Hit@5 with paired query intervals of 95\%. Right, relative estimated token cost changes over all 214 questions. Both panels use zero for the full mean. Code revisions also differ.}%
\label{fig:components}%
\end{figure}

The full system averaged USD 0.002946 per question (sample standard deviation 0.000164). The run without critique averaged USD 0.001640, a 44.3\% reduction alongside a $-0.2$ point retrieval difference (Figure~\ref{fig:components}). A retry appeared on 14, eight and 12 questions in the three full runs. Critic calls alone accounted for 44.3\% of the estimated token cost pooled across the three full runs.

The supervisor used the fast route on 191 of 214 questions in each full run. Exact agreement with expected worker sets was 195, 196 and 193 out of 214 after treating the two names for the recommendations worker as aliases. Literal comparison gave 165, 166 and 163. These differences arise in the scoring of names. The full runs selected enforcement for all eight enforcement analysis questions, yet none of their complete lists contained a target. These items are distinct from the SQL tasks.

\subsection{Answer and analytical scores}
Mean faithfulness across the three full runs was 0.966 and mean correctness was 0.743. With no retrieval the scores were 0.999 and 0.415. The near-ceiling faithfulness score with empty context makes it unsuitable as evidence of factual accuracy in this control. The citation check averaged 97.7\%, 97.0\% and 97.4\% over 153, 152 and 151 scorable responses. Section~\ref{sec:applications} illustrates how a matched identifier can accompany a misleading source label.

The execution indicator passed all 13 benchmark-designated analyst tasks per full run. Analytical calls occurred on 17, 16 and 16 questions overall. Separate final-error fields flagged one, three and one of those tasks, including a timeout in s1. For the nine result comparisons per run, row counts matched in nine, eight and nine cases. All 27 lacked the structured sample values expected by the scorer, even when answers displayed tables. The composite scores of 0.400, 0.356 and 0.400 therefore reflect only row counts. Neither the apparent execution success nor these scores determine how many numerical answers were correct.

\section{Measurement validity and sensitivity}\label{sec:validity}
\subsection{Changing the measurement while holding the answers fixed}
Earlier reference identifiers yielded 409 hits over $3\times202=606$ opportunities. An intermediate review excluded nine items and also withheld three incident items, leaving 190 eligible and 406 hits over 570 opportunities. Revisions to seven target lists accompanied the return of those three questions. Comparing the earliest and final versions explains the net change. Removing nine questions took away one hit per run at index 54. Correcting targets on the retained questions added a hit at index 110 in each run. The numerator returned to 409 and the denominator fell to 579. The difference, $100(409/579-409/606)=3.1473$ percentage points, rounds to 3.1 overall and the corresponding increase for s1 alone rounds to 3.2. The system output did not change.

The current correctness mask also differs from the one at judging. Four of the 210 retained answers have revised references at indices 108--110 and 207. The archived judges used the earlier wording. Restricting the comparison to the remaining 206 answers raises mean correctness from 0.743 to 0.750 for the full system, from 0.698 to 0.706 for vanilla and from 0.701 to 0.710 for the single agent. This restriction cannot establish how a judge would score the revised material.

Literal identifier matching gave 136, 134 and 133 hits, a full mean of 69.6\%. Vanilla remained at 60. More broadly, grouping by the complete sorted target list gave 125 groups among 193 questions, with 80 singletons and up to seven queries per group. The grouped interval for vanilla widened to $[-49.6,-29.6]$ points. After interleaving, the grouped interval relative to the full mean was $[-13.8,-0.9]$ points. Distinct lists can still refer to a common incident.

\subsection{Benchmark review}\label{sec:benchmarkreview}
In the first round, the reviewers scored 40 stratified items, 36 standard and four adversarial, on five-point scales. Each item included a question, a reference answer and the available supporting passages. The second round mixed five repaired items with ten unchanged controls under new numbers. The cards omitted the original item keys and did not label repairs. Reviewers could still have recognized individual questions. All five repairs changed the reference answer and two changed the context. The question wording stayed fixed. Table~\ref{tab:quality} retains the first-pass clarity mean and adjusts the other means for movement in controls.

\begin{table}[htbp]
\centering
\caption{Benchmark review scores on scales from 1 to 5. The fourth column counts applicable second-pass ratings used for adjustment, by group. Drift is the mean change among controls. Question clarity uses the original 80 ratings.}%
\label{tab:quality}%
\small\setlength{\tabcolsep}{3pt}
\begin{tabular*}{\linewidth}{@{\extracolsep{\fill}}lrrrrrr@{}}
\toprule
Measure & Ratings & Initial & Repair / control & Drift & Reported & Target\\
\midrule
Clarity & 80 & 4.1625 & --- & --- & 4.1625 & 4.20\\
Accuracy & 80 & 4.3500 & 10 / 20 & $+0.500$ & 4.4000 & 4.50\\
Sufficiency & 64 & 4.5469 & 4 / 18 & $-0.333$ & 4.6927 & 4.20\\
\bottomrule
\end{tabular*}
\end{table}

The reference answers gained 0.90 points on repaired items and 0.50 on controls. The adjusted mean was $4.35+(10/80)(0.90-0.50)=4.40$, below 4.50. Clarity also fell short. For context, 32 items had applicable ratings. The four affected ratings gained 2.00 while the 18 applicable control ratings declined by one third of a point. This gave $4.546875+(4/64)(2+1/3)=4.6927$ after rounding. The adjustment assumes that controls capture the drift affecting the repaired items. The small, selected sample in the second round leaves that assumption uncertain.

\subsection{Agreement between automated frameworks}
\begin{figure}[htbp]
\centering
\includegraphics[width=\linewidth]{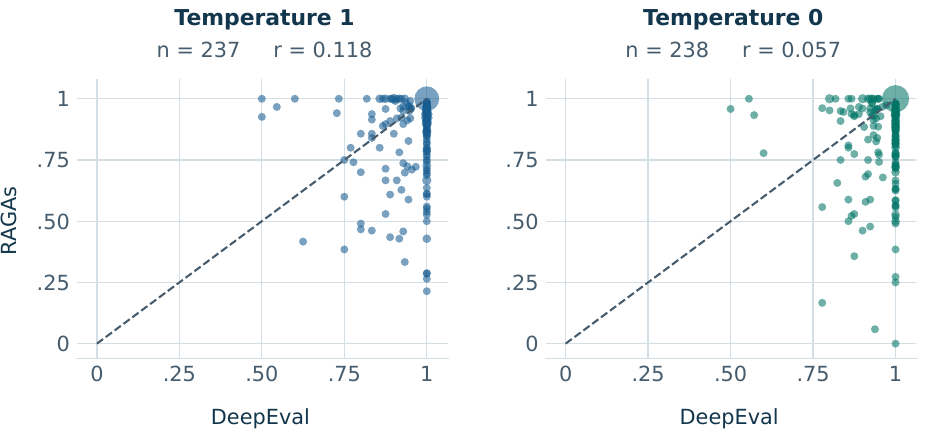}%
\caption{Paired faithfulness scores from one generation. Each marker locates observed pairs, with larger areas for repeated coordinates. Dashed lines denote equal scores. Pearson correlation measures association and can be weak even when both marginal means are high.}%
\label{fig:frameworks}%
\end{figure}

A separate generation spans all 238 questions. We compared DeepEval and RAGAs faithfulness with the same \texttt{qwen3.7-flash} judge at each recorded temperature (Figure~\ref{fig:frameworks}). At temperature one, RAGAs lacked one score at index 228. The 237 pairs averaged 0.955 and 0.866, respectively. Pearson's $r$ was 0.118 (paired bootstrap 95\% interval $-0.017$ to 0.280). At zero, all 238 pairs averaged 0.960 and 0.864 with $r=0.057$ ($-0.062$ to 0.202).

DeepEval assigned the maximum to 158 of 238 responses at each temperature. Both frameworks assigned the maximum to 48 responses at temperature 1 and 59 at temperature 0. This concentration limits score variation. The paired mean differences were 0.089 and 0.096, with respective intervals of 0.066--0.113 and 0.072--0.122. Lowering temperature left substantial disagreement. A separate RAGAs grading with \texttt{deepseek-v4-flash} at temperature one averaged 0.781 across 238 responses. Model severity, grading procedure and any preference for a model family cannot be separated by this comparison.

\section{Applications to chemical process safety}\label{sec:applications}
\subsection{Piping inspection at a resin plant}
Question 62 (zero-based) asks what deficiency OSHA cited in the piping inspection and testing procedures at a resin plant in Delaware, Ohio. In s1 the supervisor called the incident, enforcement and regulations workers. The third record, \texttt{osha\_genduty\_339054025\_01005}, matched the target. It ranked first in s2 and third in s3 and was absent from both document comparators' complete lists.

The s1 answer identified inspection and testing under 29 CFR 1910.119(j)(4)(ii) and described deficiencies involving inspector certification records, thickness measurements and corrosion rate. The retrieved text matches the local enforcement narrative for inspection 339054025, citation 01005. Joining those identifiers to the structured violation file returns \texttt{19100119 J04 II}, consistent with the paragraph cited in the prose \cite{psm}. Yet the displayed source label repeats the collection metadata, 5(a)(1), pointing the reader toward the General Duty Clause.

The lookup thus succeeded while the source label could misdirect a reviewer. Checking the record requires both inspection and citation identifiers. An engineer considering a different line would also need its service history, inspection method and applicable engineering practices. The case supplies an example of an inspection deficiency. It cannot establish the condition of that other line or the cause of a release.

\subsection{Process hazard analysis and notification}
Question 120 asks what the CSB recommended to AL Solutions regarding a PHA and local fire authorities. In s1 the recommendations worker returned the target first. The draft identified recommendation 2011-3-I-WV-R4 and described a PHA under Section 12.2.5 of the National Fire Protection Association's NFPA 484-2012, with a copy to the local fire department or the authority enforcing the fire code. The CSB status summary confirms both the analysis and the alternative recipients \cite{als}.

AL Solutions reported implementation but did not supply the requested documentation. The CSB recorded closure as unacceptable action with no response received. Implementation therefore remains unverified. A reviewer must check the recipient, the cited edition and the status separately. The target was absent in s2 and s3 and at position 23 in vanilla. A correct description of the requested action in one run can conceal unstable retrieval.

\subsection{Revisiting the enforcement counts of Wang et al.}\label{sec:replay}
Wang et al.\ \cite{wang} examined CSB incidents from 2010--2019, company incident material from 2017--2020 and OSHA enforcement data over a separate period. We compared twelve counts from Tables 5--8 of that study with archived analytical results. We also examined how the relative frequency of five cited PSM paragraphs changed when we excluded deleted records. We then executed the retained SQL definitions in DuckDB 2.0.0 using local inspection and structured violation files. Each execution reproduced its archived count (Table~\ref{tab:osha}). These are fixed queries, independent of the benchmark analyst tasks.

\begin{table}[htbp]
\centering
\caption{Chemical manufacturing counts (NAICS 325 unless marked 3251). Archived equals the local replay in every row. Residual is archived minus published. Relative differences use the published count as denominator. Excl.\ X shows the separate sensitivity analysis without rows marked deleted. Lettered paragraphs belong to 29 CFR 1910.119.}%
\label{tab:osha}%
\small\setlength{\tabcolsep}{3pt}
\begin{tabular*}{\linewidth}{@{\extracolsep{\fill}}lrrrrr@{}}
\toprule
Measure & Published & Archived & Residual & Relative (\%) & Excl. X\\
\midrule
Cited inspections & 5,067 & 5,298 & $+231$ & $+4.56$ & 5,178\\
Violations & 23,837 & 25,069 & $+1{,}232$ & $+5.17$ & 23,196\\
Part 1910 & 19,921 & 20,438 & $+517$ & $+2.60$ & 18,858\\
Subpart H & 4,374 & 4,234 & $-140$ & $-3.20$ & 3,647\\
Section 1910.119 & 3,020 & 3,268 & $+248$ & $+8.21$ & 2,799\\
(j) Mechanical integrity & 615 & 665 & $+50$ & $+8.13$ & 586\\
(d) Process safety information & 594 & 639 & $+45$ & $+7.58$ & 563\\
(e) Process hazard analysis & 542 & 580 & $+38$ & $+7.01$ & 494\\
(f) Operating procedures & 521 & 566 & $+45$ & $+8.64$ & 473\\
(l) Management of change & 224 & 246 & $+22$ & $+9.82$ & 201\\
Violations, 3251 & 4,952 & 5,563 & $+611$ & $+12.34$ & 4,963\\
Section 1910.119, 3251 & 1,265 & 1,453 & $+188$ & $+14.86$ & 1,252\\
\bottomrule
\end{tabular*}
\end{table}

The queries join on inspection activity number and select inspection opening dates from January 1, 2010 through August 31, 2020, inclusive. They match industry codes beginning with 325, narrowed to 3251 for basic chemical manufacturing in the last two rows. The first counts distinct inspections with joined violations. The others count joined rows, with standard-code filters where indicated. The archived queries include rows flagged as deleted. Prefix tests approximate the regulatory groupings. For example, the Subpart H query combines three code prefixes. Its coverage should be checked against individual standards before interpreting that row as an exhaustive regulatory count.

\begin{figure}[htbp]
\centering
\includegraphics[width=\linewidth]{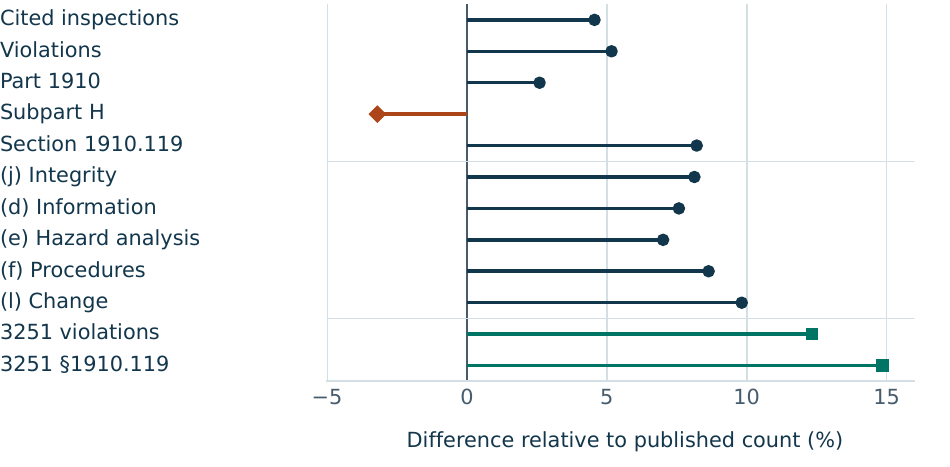}%
\caption{Signed differences between archived queries and published counts, divided by published counts. The diamond marks the one negative residual. Squares identify the narrower industry subset. Overlapping rows describe different levels of aggregation.}%
\label{fig:enforcement}%
\end{figure}

For published count $P_i$ and archived count $Q_i$, the mean absolute percentage error is
\[
 \mathrm{MAPE}=\frac{100}{12}\sum_{i=1}^{12}\frac{|Q_i-P_i|}{P_i}=7.68\%.
\]
Eleven counts exceed the published values. Subpart H is lower by 140 (Figure~\ref{fig:enforcement}). The broader totals contain some of the same rows as the paragraph counts. The mean weights each comparison equally and cannot estimate the fraction of erroneous records. Changes in case history, parsing rules and selection criteria are possible explanations. Identifying the cause requires a comparison of individual records from both snapshots.

To test sensitivity to record status we repeated all twelve queries, excluding only violations with \texttt{delete\_flag} equal to X, the deletion indicator in the accompanying OSHA data dictionary. This removed 1,873 of 25,069 joined violation rows. The total fell to 23,196 and its residual changed from $+1{,}232$ to $-641$. The Section 1910.119 count fell from 3,268 to 2,799. MAPE declined to 6.14\%, although the Subpart H discrepancy grew. These are alternative inclusion rules on the same files. The smaller mean does not establish which rule the original investigators used.

\subsection{Which enforcement patterns persisted?}
The five PSM paragraphs in Table~\ref{tab:osha} ranked in the same order in the published study, the archived replay and the replay excluding deleted rows. Mechanical integrity led in each, followed by process safety information, process hazard analysis, operating procedures and management of change. The lead over process safety information was 21, 26 and 23 violations, respectively. The comparison does not cover the remaining PSM paragraphs.

Dividing mechanical integrity violations by all Section 1910.119 violations in the same column gives $615/3{,}020$ (20.36\%), $665/3{,}268$ (20.35\%) and $586/2{,}799$ (20.94\%), respectively. The difference from the published mechanical integrity count changes from $+50$ to $-29$ when deleted rows are excluded. Its share remains close to one fifth under either rule. These proportions describe the composition of cited violations. They do not estimate how often mechanical integrity deficiencies occur in plants or cause incidents.

\subsection{When a contributing-factor table encodes the expected result}\label{sec:factororigin}
One response card (CARD-001) requests a ranking of 18 supplied factors for 2010--2019. Its response draws on an aggregate and lists incidents as evidence for design. The input builder for the present study cycles through years and subsectors to create 43 names, assigns factors from a list aligned with the published findings and selects operating modes to approach a target distribution. One generated identifier, \texttt{Chemical\_Process\_Release\_3252\_2018\_08}, is assigned to startup and includes design. It appears among 11 distinct generated names common to the analytical context and CARD-001.

The response flags missing dates in the displayed aggregate. The data analyst's saved SQL explicitly selects 2010--2019 without a sector filter. Replaying it reproduced all 18 displayed category, count, mention and rank combinations. Excluding two 2020 names (six rows) leaves 231 rows and 77 names. These include all 43 constructed cases and 34 others, of which only 12 carry the NAICS 325 flag. The published study combined 24 CSB and 55 company cases \cite{wang}. The equal starting totals of 79 therefore describe different populations. The 43 constructed names originate in our derived file. We could not independently verify the other 36 names in that file. Even a correct query inherits the assumptions used to construct it. A new ranking would require case selection, factor coding and attribution to original passages independently of the expected ordering.

\section{Response review}\label{sec:human}
\subsection{Comparison with published findings and response versions}
The same two experts independently scored 15 response cards after reviewing the benchmark. Each card presented a question, a candidate answer, supporting material and a reference finding from Wang et al.\ \cite{wang}. Some questions were paraphrases of one another. Reviewers saw the reference finding while the system name was withheld. Task wording could still reveal the condition.

A manifest links each card to its question. Eleven answers changed between the generation identified by the automated scores and the later generation. All 15 retained card responses match the later generation, including four unchanged texts. We paired ratings by card identifier and kept the earlier automated scores separate. The author reports that the two delivered packets are identifiable, although independent confirmation of their contents remains unavailable.

\subsection{Concordance and category judgments}
The rubric assigns 0 for contradiction, 1 for insufficient support, 2 for partial support and 3 for full concordance. For three numerical OSHA comparisons, the guide allowed a match to either the published counts or the recomputed values for full credit. Thus even full agreement under this rule cannot resolve a count discrepancy. A second field classifies additional content as supported in the literature, novel and judged verified, hallucinatory or contradictory.

\begin{table}[htbp]
\centering
\caption{Pooled response review scores. The two reviewers each scored 15 cards. The first four columns of counts describe agreement with the reference finding. The final two columns describe the separate judgments of additional content.}%
\label{tab:cards}%
\small\setlength{\tabcolsep}{3pt}
\begin{tabular*}{\linewidth}{@{\extracolsep{\fill}}lrrrrrrrr@{}}
\toprule
Reviews & Score 0 & Score 1 & Score 2 & Score 3 & Points & Mean & Supported & Novel\\
\midrule
30 & 0 & 5 & 7 & 18 & 73 & 2.43 & 25 & 5\\
\bottomrule
\end{tabular*}
\end{table}

\begin{figure}[htbp]
\centering
\includegraphics[width=\linewidth]{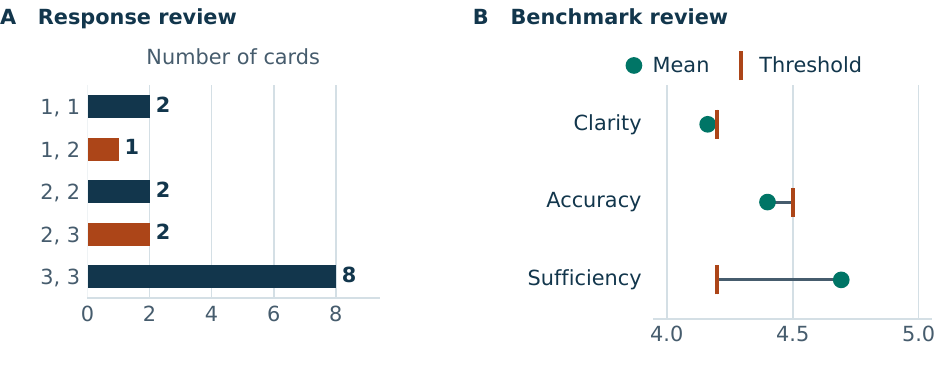}%
\caption{A. Response review. Each bar counts cards with the indicated pair of scores, sorted within each pair. Equal scores indicate exact agreement. B. Benchmark review. Means and thresholds on five-point scales, expanded to show the region from four to five. The two assessments concern different objects.}%
\label{fig:ratings}%
\end{figure}

The reviewers awarded 73 points in 30 reviews, a mean of 2.43 out of 3, or 81.1\% of the attainable total (Table~\ref{tab:cards}). Exact agreement was 12/15 (80\%) and all differences were within one point. Figure~\ref{fig:ratings} shows how frequently both reviewers assigned the highest score. Quadratic-weighted Cohen's $\kappa$ was 0.830 and the two-way random, absolute-agreement intraclass correlation for two ratings averaged together, ICC(2,2), was 0.913 \cite{kappa,icc}. The small number of cards and reviewers limits generalization.

Of 30 category judgments, 25 indicated literature support. One reviewer assigned all five remaining judgments to the category for novel material judged verified. These five judgments represent leads for further investigation. Establishing a new finding would require tracing each claim to an independent source and checking whether the earlier study had already reported it. Neither reviewer selected hallucination or contradiction. Agreement with published findings cannot verify the origin of the underlying incident records (Section~\ref{sec:factororigin}). These judgments cannot establish a discovery rate or rule out unsupported claims.

\section{Discussion}
\subsection{Finding relevant evidence during manual review}
An engineer screening a long list of records may overlook an inspection if the first several results all describe regulations. The full system placed a target in the first five results for 70.6\% of eligible questions, compared with 31.1\% for conventional RAG. Across complete lists, the corresponding counts were much closer, averaging 142 questions for the full system versus 140 for conventional RAG. The main observed advantage was earlier access to a relevant record. A match to a document identifier leaves the engineer responsible for locating the passage that supports the claim.

The distinction was particularly marked for incident questions. Across the 35 questions, the full system returned 25, 24 and 23 top-five hits in its three runs. Vanilla returned none, rising to 17 after interleaving (Table~\ref{tab:categories}). Conversely, the full system missed the designated source for all eight enforcement analysis questions at every recorded depth. An engineer could therefore miss a relevant record even when the system returns plausible alternatives.

Interleaving provides a useful test because it cannot add an unseen document. Its largest gains came where the first collection had displaced virtually all enforcement and incident evidence. The reduction from 49 to 45 regulatory hits for vanilla shows the cost of using that same rule when the first source is already appropriate. Giving collections equal turns is a plausible control for a future experiment. The remaining gap may reflect differences in query construction, filtering, selection and reranking. It cannot be assigned solely to coordination.

The within-tool results are consistent with a role for reranking after fusion \cite{rrf,cross}. In particular, the run without reranking found a target in 132 lists and in the first five positions of only 100. A direct test of ranking would save the same pre-rerank pool for both conditions, vary only the ranking function and compare the position of the passage that supports each claim. The present records do not supply those paired pools.

\subsection{What merits additional computation}
The option with the lowest estimated token cost among the recorded routed variants omitted critique. Because a critic sees a draft after retrieval, its effect should be evaluated on the statements it retains, qualifies or removes. A useful endpoint for the piping case would be whether a reviewer catches the inconsistent source label. Another would be whether the answer states when a calculation lacks a date filter. Proximity of two retrieval scores cannot resolve either question. Cost per supported answer would also require accounting for verification time and the cost of following an incorrect lead.

The disagreement between grading frameworks is especially important for process safety. A statement may accurately summarize a constructed table and receive high support relative to its context. That does not turn the table into an incident history. Likewise, a citation can identify a recommendation without establishing implementation. These examples complement work on citation support \cite{cite} and HAZOP scenario validity \cite{lee} by identifying an additional source of uncertainty in the population represented by the cited material.

\subsection{Extending the earlier comparison of incidents and enforcement}
Wang et al.\ \cite{wang} identified preventive maintenance as a recurring contributor to incidents. To investigate a specific maintenance practice, an engineer can use the agents to locate inspection narratives and compare them with the applicable requirements. In the resin plant example (Section~\ref{sec:applications}), the agents retrieved a piping citation that both comparators missed. Checking its inspection and citation identifiers showed that the narrative and structured record agreed on the mechanical integrity provision, while the displayed label pointed to the General Duty Clause. Relying on that label could exclude the record from a review of inspection deficiencies.

The fixed queries extended the published comparison by testing its sensitivity to the inclusion of deleted records. Excluding those records reversed the sign of the difference in total violations relative to the published count. Yet mechanical integrity retained the largest share among the five selected provisions. The distinction matters when choosing topics for an audit, where relative frequency may guide an initial search even while the exact count remains uncertain. Citation frequency alone cannot establish the risk at a particular plant.

Tracing an agent's ranking to the incident file revealed that some factor assignments reflected the expected ordering. An independent extension would require a new register of eligible investigations. Agents could extract candidate passages for each factor and flag competing interpretations. Engineers could then classify the evidence before seeing the published ranking and document why each case was included. This procedure would allow an explicit check for overlooked evidence in both manual and assisted reviews.

\subsection{How a plant team could use the evidence}
\textbf{Preparing a process hazard analysis.}
For a covered process, OSHA's PHA provisions address prior incidents with serious potential consequences, the controls in place and the implications of their failure \cite{psm}. Before a review meeting, an engineer could ask for incidents involving similar equipment, process conditions and failure mechanisms. For each candidate, the agents could assemble the investigation passage, the associated recommendation and its status. The team could compare the reported safeguards with the current process drawings and test records. An action reported by the recipient but lacking verification, as in the AL Solutions example, would become a question for follow-up.

\textbf{Checking mechanical integrity and proposed changes.}
A useful search must distinguish similar equipment exposed to different damage mechanisms. For example, following the Chevron Richmond refinery fire, the CSB recommended addressing the potential for accelerated sulfidation in individual low-silicon carbon steel components \cite{csbrichmond}. This external example illustrates a search strategy beyond the benchmark. An engineer evaluating a proposed change in service could ask which component materials and operating conditions made the precedent relevant. The team would compare the retrieved evidence with the site's material records, corrosion history and technical basis for the change \cite{psm}. Missing material specifications would leave the analogy unresolved.

\textbf{Following corrective actions across sites.}
A central process safety group could compare the retrieved hazards with its site inventory and ask each affected site how it addressed the recommendation. A useful record would include the source, the responsible engineer, the reason for accepting or rejecting the analogy, and the evidence that the action was effective. In keeping with guidance on process safety indicators \cite{hsg254}, a pilot could track how many actions due for verification have documented checks of the affected control. Counting generated recommendations alone would say little about whether that control works.

A site trial could compare manual and agent-assisted reviews of matched cases against an independently annotated set of relevant passages. Outcomes should include total review time, missed evidence and unsupported recommendations accepted by the team. A third group using interleaved search results would help distinguish the contribution of agent assistance from the effect of presenting records in a different order.

\section{Limitations and future work}
\label{sec:limits}
The benchmark mixes sectors and includes template-derived questions, repeated targets and known identifiers. Reference-answer accuracy and question clarity fell below the study thresholds. A stronger test would collect independently written tasks from several sites, hold out incident families and time periods, and separate identifier lookup from open-ended discovery. Blinded reviewers could annotate all supporting spans and record cases where no available record answers the question. Public reports may also have been present in model training. The available evidence cannot quantify that overlap.

Only the full system has repeated executions. Code differences, ordering conventions and unequal budgets confound the component estimates. A prospective experiment should use one executable revision and a fixed index, repeat every condition, and compare pooled ranking, interleaving and routing under both equal candidate counts and equal token budgets. Saving pre-fusion lists, filters, backend choices, draft revisions and structured SQL outputs would make it possible to identify where a failure arose. The two judge settings sample only a small part of the variation in automated evaluation.

CSB investigations are selected events, and enforcement frequencies depend on where inspections occur and what is cited. Neither is a probability sample of plant operation. Constructed incident rows and incomplete coverage of company material further prevent population inference. Independent coders should establish a case register, align dates and industry codes and assign factors without seeing the reference ranking. The study should preserve disagreements and maintain a passage-level link for each assignment.

Both assessments relied on the same two reviewers. Prior professional ties could have influenced their judgments in both reviews. The retained response review records do not establish the exact excerpts each reviewer saw. A larger study should preserve each packet and its file hash before distribution, document reviewer roles and procedures, and distinguish professional judgment from independent record checking.

\section{Conclusions}
The multi-agent system placed relevant records earlier in search results. Across 193 eligible questions, mean Hit@5 was 70.6\%, compared with 31.1\% for conventional RAG and 63.2\% after interleaving the same conventional results. Checking the piping citation retrieved by the agents against the violation record exposed a misleading source label.

Revisiting the analysis of Wang et al.\ \cite{wang} also showed which findings depend on record selection. In a separate analysis using fixed queries, all five selected PSM provisions retained their order under both counting rules. Mechanical integrity accounted for about one fifth of PSM violations in each case. Our derived incident file contained 43 constructed cases, preventing independent verification of the earlier ranking of contributing factors.

Agents could help engineers assemble evidence for hazard analyses and mechanical integrity reviews. Field studies should test whether this reduces review time or omissions and improves safety outcomes.

\section*{Data, code and reproducibility}
The \href{https://github.com/MaxYichenWang/chemical-process-safety-agent/releases/tag/v0.1.0}{Chemical Process Safety Agent framework v0.1.0} is available under the MIT License. Yichen Wang's \href{https://huggingface.co/datasets/maxyichenwang/chemical-process-safety-bench/tree/5df65a45b9607cab1e13b296db14a70591282040}{Chemical Process Safety Bench, version 1.1}~\cite{cpsbench11} is publicly available on Hugging Face. The \href{https://creativecommons.org/licenses/by/4.0/}{CC BY 4.0 license} covers the creator's contributions. Third-party material retains its original terms.

The 214 standard questions include 13 analytical tasks, twelve with reference SQL and nine with stored results. A further 24 questions are adversarial. Version 1.1 adds stable IDs, retains questions, current answers, evidence IDs and scoring masks, and omits source excerpts and repair records. Original annotations and individual assessments remain confidential.

The experiments used earlier snapshots (Appendix~\ref{app:versions}). We replayed archived rankings for 193 eligible questions (Table~\ref{tab:systems}). Mean Hit@5 was $(138+136+135)/(3\times193)=409/579$, or 70.6\%. Regeneration requires the original corpus, database, models and configurations. The historical mask selected 208 answers. Our retrospective analysis covered 210, including 206 with unchanged references in the sensitivity analysis.

\section*{Contributions, funding and interests}
Yichen Wang led the study design, software development, data curation, analysis, validation and writing. Wang funded the work personally and reports no competing interests. Wang was a coauthor of the earlier study used as a reference \cite{wang}.

\noindent\textbf{Research ethics.} No institutional review board or ethics committee review was obtained. The author identified no mandatory requirement for this independent, self-funded, nonclinical evaluation.

\section*{Use of AI tools}
The author used ChatGPT and Codex (OpenAI) and Claude and Claude Code (Anthropic) to assist with literature searches, analysis, figure code, drafting, editing and review. The response review records also document AI assistance in writing or formatting summaries after the reviewers had scored the responses. These uses were separate from model evaluation. The author takes responsibility for the evidence and text.

\appendix
\section{Reconstruction of the recorded configurations}\label{app:versions}
The full runs and comparators report revision \texttt{c7d60b57}. The full identifiers end in the sample number, as in \texttt{full\_system\_s1}. Append \texttt{vanilla}, \texttt{single\_agent} or \texttt{no\_retrieval} to the prefix \texttt{comparator\_} for each baseline. The four variants report revision \texttt{49023600}. Their identifiers combine \texttt{ablation\_no\_} with \texttt{hybrid}, \texttt{critic}, \texttt{premise} or \texttt{reform}. The first of these variants bypasses reranking after RRF by disabling \texttt{HYBRID\_RERANK\_ENABLED}. The groups have different tier labels (T2 and T1) despite identical configured role models. The earlier comparator source imports a tool registry from a module that does not define it. The later revision imports it from the workers module. The recorded version alone therefore does not establish the exact runtime bindings.

Historical dependency specifications include LangGraph 0.0.26, ChromaDB 0.4.22, DuckDB 0.9.2 and sentence-transformers 2.2.2 as lower bounds. For a score reconstruction, first align the question strings in dataset order and verify the generation digest in each score file. The generation dataset digest begins \texttt{f32697d0} for s1 and vanilla and \texttt{4da51955} otherwise. Deterministic scoring uses revision \texttt{48c09a03} with dataset \texttt{8e2d64a3}. The main judgment files report \texttt{1b8db99c} with dataset \texttt{7a37fd1a}. The judgment snapshot designates 208 answers as gradable. The 210-item analysis applies the current mask retrospectively to stored scores.

For the separate framework study, use generation \texttt{c1063c90ad9f} in \texttt{eval\_2026-07-31\_DP\_T2\_v1}. For the response review, automated scores identify \texttt{b99d7cddfd1f} and the retained responses match \texttt{e4ddcb08f88a}. Digest prefixes identify versions of the data objects.

\section{Scoring and uncertainty details}\label{app:statistics}
Exclude zero-based rows 202--213, 50--55 and 123--125 from retrieval. For answer correctness exclude 124 and 211--213. The analyst execution set consists of row 104 and 202--213, and the numerical scoring set uses 202--210. Keep context order and duplicate positions. At cutoffs 1, 3, 5, 10 and 20 the hit counts for s1 are 106, 136, 138, 141 and 143. At the same cutoffs vanilla gives 51, 57, 60, 66 and 123 and the single agent gives 43, 55, 56, 67 and 122.

Initialize NumPy PCG64 with seed 42 separately for each bootstrap design. Draw 193 indices or 125 groups with replacement per replicate. Form groups in order of first appearance using sorted unmodified target lists. Divide each resampled group total by the number of queries drawn, retaining multiplicities. For each framework comparison resample complete pairs and recompute the correlation and mean difference over 10,000 draws.

For two-sided tests center paired differences at zero, then count bootstrap means at least as large in absolute value as the original mean difference. Add one to the count and divide by 10,001. Holm's step-down procedure at 0.05 covers 21 comparator and 28 component tests separately. Each configuration contributes Hit@5, NDCG@5, MRR, faithfulness, the judge's hallucination measure, correctness and exact tool selection. Only paired available scores enter a test. The comparator designs select all four search tools or none, making exact tool agreement zero throughout. That contrast measures a design constraint. The intervals are pointwise. The additional ordering diagnostics are exploratory and outside these families. Failure to reject a difference cannot establish equivalence.

We used the original reviewer order for agreement calculations. Only the display in Figure~\ref{fig:ratings} sorts the pairs. For the card matrix let $O_{ij}$ be the observed proportion at scores $i,j$ and $E_{ij}$ the product of marginal proportions. We used
\[
 \kappa_w=1-\frac{\sum_{i,j}(i-j)^2 O_{ij}}{\sum_{i,j}(i-j)^2 E_{ij}},
 \qquad
 \mathrm{ICC}(2,2)=\frac{M_c-M_e}{M_c+(M_r-M_e)/15},
\]
where the two-way analysis gives mean squares of 1.13333 for cards ($M_c$), 0.30000 for raters ($M_r$) and 0.08571 for residuals ($M_e$). The ICC describes the mean of two ratings on a numerical scale. Generalizing it requires exchangeability of raters and cards.

\section{Prompt and evidence examples}
The MIT-licensed \href{https://github.com/MaxYichenWang/chemical-process-safety-agent/blob/v0.1.0/src/evaluation/scoring/deepeval_layer.py}{evaluation code} uses the following G-Eval correctness criterion from revision \texttt{1b8db99c}. We reproduce it verbatim. \emph{Determine whether the actual output is factually correct based on the expected output.} The criterion supplies an answer as a reference. It cannot detect a shared error simply by comparing the two texts.

The following question appears verbatim at zero-based index 120 of the main split of Yichen Wang's \emph{Chemical Process Safety Bench}, version 1.1 (unchanged from the study snapshot, CC BY 4.0 for author-owned content). \emph{What recommendation did the CSB issue for AL Solutions regarding process hazard analysis and notification to local fire authorities?} Section~\ref{sec:applications} distinguishes a correct description of the action requested from evidence about its closure.

\begin{samepage}
A proposed follow-up for human review, outside the evaluated prompts, is to record the recommendation identifier, intended recipient, referenced edition, action and status in separate fields. For an enforcement count the corresponding fields are inspection key, date interval, industry prefix, standard filter and counting unit.\par
\end{samepage}

\bibliographystyle{unsrtnat}
\bibliography{references}
\end{document}